\documentclass[aps,prd,reprint,superscriptaddress,nofootinbib]{revtex4-2}
\usepackage{amsmath,amssymb,bm,graphicx,hyperref}
\usepackage{microtype}
\usepackage{booktabs}
\hypersetup{hidelinks}

\newcommand{\eps}{\epsilon}
\newcommand{\Om}{\Omega}
\newcommand{\Kc}{\mathcal{K}}
\newcommand{\Fc}{\mathcal{F}}

\begin{document}

\title{Soft cavity modes and the scalar response of a Schwarzschild star near the Buchdahl limit}
\author{Madhur Mehta}
\affiliation{Department of Physics, University of California, Santa Barbara, California 93106, USA}
\date{\today}

\begin{abstract}
When is a low-frequency expansion enough to describe how a compact object responds to a wave? We study a massless scalar monopole in a constant-density Schwarzschild star approaching the Buchdahl limit, $2M/R=8/9-\epsilon$. As the central redshift diverges, a tower of interior modes moves down to $\omega R\sim\sqrt{\epsilon}$. These modes set the radius of convergence of the local derivative expansion of the finite-radius response, which therefore shrinks as $\sqrt{\epsilon}$. In the double-scaling limit $\epsilon\to0$ at fixed $\lambda=\omega R\sqrt{2/\epsilon}$, the central problem is exactly solvable. After the quadratic term is subtracted, the response is $\epsilon^{3/2}$ times a closed-form meromorphic function of $\lambda$, so its residues in $\lambda$ vanish as $\epsilon^{3/2}$. The quadratic coefficient stays finite, while the higher coefficients diverge as $k_{2j}\propto\epsilon^{3/2-j}$. Carrying the response through the Schwarzschild exterior, we find that away from the soft modes the scattering amplitude differs from that of the quadratic truncation only at $O(\epsilon^{3/2})$, while near a mode the same pole produces an ultranarrow resonance. We separate the poles of the finite-radius response from the quasinormal modes of the full star, and derive the shift between them and the asymptotic width of each mode. At fixed $\omega R\ll1$ instead, the resonances become dense, and averaging over a frequency window wide compared with their spacing but narrow compared with $\omega$ turns the lossless pole tower into an effective dissipative response, with monopole capture cross section $\overline{\sigma}_a=81\pi\,\omega^2R^4[1+O(\omega R)]$. The lowest pole thus plays two separate roles: its location sets where the local expansion fails, while its residue sets how strongly the interior shows up outside.
\end{abstract}
\maketitle

\section{Introduction}
\label{sec:introduction}

We usually describe how a compact object responds to a slowly varying field by a few coefficients in a low-frequency expansion: a Love number, a dissipation coefficient, and perhaps a few higher-derivative terms~\cite{Binnington:2009bb,Kol:2011vg,Hui:2021vcv}. These are the finite-size couplings of an effective description~\cite{Goldberger:2004jt,Goldberger:2005cd,Porto:2016pyg}. The expansion works only if the frequencies we probe are well below every internal scale of the object. If an internal mode moves to low frequency, the expansion must fail earlier. But does the interior then also become easier to see from outside? That depends on where the mode sits, and also on how strongly it couples to the exterior.

Ultracompact stars are a natural place to ask this. Their long-lived trapped modes, from potential wells and light-ring trapping, have been studied extensively~\cite{ChandrasekharFerrari1991,Cardoso2014,Volkel:2017ofl,Kokkotas:1999bd}. The constant-density Schwarzschild star\footnote{The constant-density star is not a realistic stellar model: its fluid is incompressible, with infinite sound speed, and its density jumps at the surface. It is useful because it is exactly solvable and approaches the Buchdahl bound $2M/R<8/9$~\cite{Buchdahl1959} as $\epsilon\to0$.} near the Buchdahl limit is a particularly simple case, in which the central redshift alone produces a new low-frequency scale. Writing
\begin{equation}
 \frac{2M}{R}=\frac89-\eps,
 \qquad
 \eps\to0^+,
\end{equation}
the lapse at the center goes to zero, so light takes longer and longer to cross the central region: the crossing time grows as $T_{\rm opt}\simeq\pi R/\sqrt{2\eps}$ (see, e.g.,~\cite{Flambaum2012,Ferrari:2000sr,Cardoso:2017cqb,Zimmerman:2023hua}; Sec.~\ref{sec:soft}). The lowest standing waves of a scalar field in the star therefore have frequencies $\omega_n$ with
\begin{equation}
 \Om_n\equiv\omega_nR\sim\sqrt{\eps}.
\end{equation}
It is convenient to measure frequencies on this scale by $\lambda\equiv\Om\sqrt{2/\eps}$, in which the modes sit at $\lambda_n=2n+3$ to leading order (Sec.~\ref{sec:soft}).

Flambaum, Gossel, and Gribakin~\cite{Flambaum2012} studied the resulting low-frequency scalar resonances. They found the leading spectrum and showed that, at fixed mode number, the widths $\Gamma_n\equiv-2\,{\rm Im}\,\omega_n$ scale as $\eps^{5/2}$. Their analytic treatment obtained the correct parametric dependence of the widths, while the dimensionless coefficient was subsequently determined by fitting their numerical results, giving \(B\simeq28\). We recover both scalings and compute the asymptotic width coefficient of each mode analytically (Sec.~\ref{sec:observables}),
\begin{equation}
 \Gamma_n R
 =
 \frac{81}{\sqrt2\pi}
 \left(1-\frac{1}{\lambda_n^2}\right)
 \sqrt{\eps}\,\Om_n^4 .
 \label{eq:introwidth}
\end{equation}
For the mode used in the fit of Ref.~\cite{Flambaum2012}, $\lambda_n=9$, the asymptotic coefficient is $80/(\sqrt2\pi)\simeq18.0$. Their value \(\simeq28\) is close to the effective coefficient at \(\eps\sim10^{-4}\); as \(\eps\to0\) it decreases toward \(18.0\).

More recently, Dulinayan and Grosvenor~\cite{Dulinayan2026} solved the Klein--Gordon equation exactly in the constant-density interior, for general coupling and mass, in terms of general Heun functions. At the Buchdahl limit two singular points of their equation merge at the center, and at fixed nonzero frequency the equation reduces exactly to a confluent Heun equation, which takes hypergeometric form in the static limit. Here we instead hold \(\Omega/\sqrt{\epsilon}\) fixed, keeping the soft modes at finite scaled frequency. This double scaling resolves the central region of size \(\sqrt{\epsilon}\) that is collapsed by the strict confluent limit; there the \(x^2\) and \(\epsilon\) terms in the lapse remain comparable, and the exact interior equation reduces to a trigonometric P\"oschl--Teller equation. Outside this region the frequency enters only perturbatively. The large-\(\lambda\) limit of our result connects to their fixed-frequency regime only for \(\Omega\ll1\), where the overlap \(a\sqrt{2}\,\Omega\ll x\ll1\) remains open, whereas their confluent Heun description also holds for fixed \(\Omega\gtrsim1\). Matching through the outer star then gives the surface response, its poles, and their residues in closed form.

We ask what these resonances mean for an effective description of the star. We use the finite-radius response of Cavity EFT~\cite{GiddingsMehta2026}, in which the stellar interior is integrated out and replaced by a frequency-dependent boundary condition. Related finite-radius matching methods have recently been developed in Shell EFT~\cite{Kosmopoulos:2025rfj}. For the scalar monopole, the dimensionless response is the logarithmic derivative of the field at the surface,
\begin{equation}
 \Kc(\Om)
 =
 \left.\frac{\partial_x\phi}{\phi}\right|_{x=1},
 \qquad
 \Om=\omega R .
\end{equation}
Its poles are the eigenfrequencies of the regular-center, Dirichlet-surface problem, while its low-frequency expansion,
\begin{equation}
 \Kc(\Om)
 =
 k_2\Om^2+k_4\Om^4+\cdots ,
\end{equation}
gives the local finite-radius couplings.

These are not Love numbers. The tidal response function, whose low-frequency coefficients are the Love numbers~\cite{Binnington:2009bb,Hui:2021vcv}, is read off from the exterior solution far from the body, while $\Kc$ is boundary data at the surface. The two are related by propagation through the exterior, a M\"obius map with frequency-dependent coefficients~\cite{McLoughlin:2026cnd,GiddingsMehta2026}. Up to a linear map (see below Eq.~\eqref{eq:rescond}), $\Kc$ is the surface impedance of Ref.~\cite{McLoughlin:2026cnd}, which for gravitational perturbations of lossless compact objects obeys positivity and mode-sum constraints; its poles, which are modes of the body with a fixed surface, become quasinormal modes only after matching to an outgoing exterior solution. We work with $\Kc$ because it depends only on the interior: its poles and residues are those of the interior problem alone. Frequency-dependent response functions whose poles encode internal modes, and the associated breakdown of an adiabatic expansion near resonance, are familiar from effective descriptions of dynamical tides~\cite{ChakrabartiDelsateSteinhoff2013,SteinhoffHindererBuonannoTaracchini2016}. The near-Buchdahl star gives a scalar example in which the pole locations, their residues, and their relation to the quasinormal modes can all be computed analytically as an internal scale goes to zero. 

In the double-scaling limit
\begin{equation}
 \eps\to0,
 \qquad
 \lambda\equiv
 \Om\sqrt{\frac{2}{\eps}}
 \quad\text{fixed},
\end{equation}
the central problem becomes a trigonometric P\"oschl--Teller equation, which we solve exactly. Matching this solution through the outer star gives the response in closed form. After subtracting the full quadratic term, at fixed $\lambda$ away from the poles,
\begin{equation}
 \Kc-k_2(\eps)\Om^2
 =
 \eps^{3/2}G(\lambda)+o(\eps^{3/2}),
\end{equation}
where
\begin{equation}
 G(\lambda)
 =
 a^3\left[
 2\lambda(1-\lambda^2)\tan\frac{\pi\lambda}{2}
 -\pi\lambda^2
 \right],
 \qquad
 a^2=\frac{81}{8}.
\end{equation}
The function $G$ has poles at the $\lambda_n$ introduced above, with residues of order one, so the residues of $\Kc$ in $\lambda$ vanish as $\eps^{3/2}$. Writing $G$ as a sum over these poles shows each mode and its weight in the response. We check the response and the resonances against direct numerical integration of the exact radial equation.

So as the modes move to low frequency, their residues go to zero. The quadratic coefficient stays finite,
\begin{equation}
 k_2
 =
 -9I_\beta
 +2\pi a^3\sqrt{\eps}
 +O(\eps),
\end{equation}
where $I_\beta\simeq5.19$ is an integral over the star at the Buchdahl limit, given in closed form in App.~\ref{app:matching}. The higher coefficients instead diverge,
\begin{equation}
 k_{2j}\propto\eps^{3/2-j},
 \qquad
 j\ge2,
\end{equation}
and the derivative expansion converges only for
\begin{equation}
 |\Om|
 <
 3\sqrt{\frac{\eps}{2}} .
\end{equation}

What does an outside observer see? To answer this, we carry the response through the Schwarzschild exterior to the scattering amplitude. Away from the resonances, replacing the full response by its quadratic term changes the amplitude only at $O(\eps^{3/2})$. The large higher coefficients come from poles that sit close to $\Om=0$ but carry small residues. Near a pole, the small residue can be compensated by resonance.

At a pole of $\Kc$, the regular interior solution vanishes at the surface; a quasinormal mode instead matches onto a purely outgoing wave at infinity. We compute how far apart the two are. The quasinormal frequency is shifted from the pole by $O(\eps^{3/2})$ in $\lambda$ along the real axis and by $O(\eps^2)$ in $\lambda$ along the imaginary axis, which gives the width~\eqref{eq:introwidth}.

The higher coefficients of the expansion therefore diverge, while the scattering at generic frequencies stays close to the quadratic prediction. What the interior adds shows up only in narrow frequency windows near the resonances.

The same function $G(\lambda)$ also connects to the black-hole-like absorption found in Ref.~\cite{Flambaum2012}, which arises in the opposite order of limits. At fixed $\Om$ the resonances become dense, and averaging over them turns the lossless tower of poles into an effective dissipative response. This gives a coarse-grained monopole contribution to the capture cross section $\overline{\sigma}_a=81\pi\,\omega^2R^4$ at low frequency, which we confirm numerically.

We show this for a scalar monopole in one stellar model. Part of the result is general: for any lossless interior, the local expansion converges only up to the lowest pole of its response, however small its residue. Whether soft modes also decouple, and how fast, depends on the interior. Here their residues scale with the shrinking volume of the redshifted core.

The paper is organized as follows. Section~\ref{sec:framework} defines the scalar finite-radius response. Section~\ref{sec:soft} derives the critical inner problem and the soft spectrum. Section~\ref{sec:response} performs the matched asymptotic expansion, obtains the critical response and its spectral representation, and extracts the local coefficients. Section~\ref{sec:observables} connects this response to exterior scattering, derives the displacement and width of the resulting resonances, and obtains the coarse-grained absorption. Section~\ref{sec:discussion} discusses the implications and outlook. Independent checks and technical details are collected in the appendices.

\section{Setup and cavity response}
\label{sec:framework}

\subsection{Scalar field in a spherical interior}

Consider a static, spherically symmetric star of areal radius $R$ and mass $M$. We write the interior metric as
\begin{equation}
 ds^2=-N(r)^2dt^2+\frac{dr^2}{h(r)}+r^2d\Omega_2^2 ,
 \label{eq:generalmetric}
\end{equation}
and, by Birkhoff's theorem~\cite{Birkhoff1923}, the exterior is Schwarzschild,
\begin{equation}
 ds^2=-f(r)dt^2+\frac{dr^2}{f(r)}+r^2d\Omega_2^2,
 \qquad
 f(r)=1-\frac{2M}{r}.
\end{equation}
We take \(t\) to be the asymptotic time. Continuity of the induced metric gives \(N(R)^2=f_R\), where \(f_R\equiv f(R)=1-C\) and \(C\equiv2M/R\) is the compactness, while continuity of the angular component of the extrinsic curvature gives \(h(R)=f_R\). Continuity of the remaining component of the extrinsic curvature is equivalent to the usual condition \(p(R)=0\), which is satisfied by the constant-density solution. Both junction conditions~\cite{Israel:1966rt} then hold, and the surface carries no thin shell. The density, and hence $h'$, may jump at the surface, but the radial equation below depends only on $N\sqrt h$ and $N/\sqrt h$, which are continuous. The interior and exterior solutions are therefore matched by continuity of $\phi$ and $\partial_r\phi$ at $r=R$. At a regular center, $h(0)=1$ and $N'(0)=0$.

A minimally coupled massless scalar satisfies
\begin{equation}
 \Box\Phi=0 .
\end{equation}
We decompose
\begin{equation}
 \Phi=e^{-i\omega t}\phi_\ell(r)Y_{\ell m}.
\end{equation}
Introducing the dimensionless radius $x\equiv r/R$ and frequency $\Om\equiv\omega R$, and regarding $N$ and $h$ as functions of $x$, the radial equation takes the Sturm--Liouville form
\begin{align}
 (\alpha\phi_\ell')'
 +\left[
 \Om^2\beta
 -\ell(\ell+1)\frac{N}{\sqrt h}
 \right]\phi_\ell&=0,
 \nonumber\\
 \alpha=x^2N\sqrt h,\qquad
 \beta&=\frac{x^2}{N\sqrt h},
 \label{eq:radial}
\end{align}
where primes denote derivatives with respect to $x$.

\subsection{Cavity response}

We now specialize to the monopole, $\ell=0$ with $\phi\equiv \phi_0$, and normalize the solution regular at the center by $\phi(0)=1$. The response below is a logarithmic derivative and is independent of this normalization.

In the cavity effective description of Ref.~\cite{GiddingsMehta2026}, integrating out the interior gives a frequency-dependent boundary response
\begin{equation}
 K_0(\omega,\rho)
 =
 \left.
 \frac{\partial_r\phi}
 {\rho^2\,\phi}
 \right|_{r=\rho}.
\end{equation}
We take the cavity radius to be the stellar surface, $\rho=R$, and define the dimensionless response
\begin{equation}
 \Kc(\Om)
 \equiv R^3K_0(\omega,R)
 =\frac{\phi'(1)}{\phi(1)} .
 \label{eq:Kdef}
\end{equation}
This function is all the exterior monopole problem needs to know about the interior.

At zero frequency the radial equation becomes $(\alpha\phi')'=0$. Regularity at the center sets the conserved flux $\alpha\phi'$ to zero. The static solution is therefore constant, and
\begin{equation}
 \Kc(0)=0 .
 \label{eq:Kzero}
\end{equation}
For a fixed background, the regular solution and its derivative at the surface are analytic in $\Om^2$, so $\Kc$ is meromorphic in $\Om^2$. It is real for real $\Om$ away from its poles and even under $\Om\to-\Om$, so its local derivative expansion is
\begin{equation}
 \Kc(\Om)
 =
 k_2\Om^2+k_4\Om^4+k_6\Om^6+\cdots .
 \label{eq:local}
\end{equation}
The coefficients $k_{2j}$ are the local time-derivative couplings of the finite-radius effective description.

Poles of $\Kc$ occur when the solution regular at the center satisfies
\begin{equation}
 \phi(1)=0 .
\end{equation}
They are the eigenfrequencies of the regular-center, Dirichlet-surface Sturm--Liouville problem. Since this problem is self-adjoint with positive weight $\beta$, its eigenvalues $\Om_n^2$ are real and positive, so the poles lie on the real axis at $\Om=\pm\Om_n$. The quasinormal modes of the full star are different: they also require a purely outgoing solution at infinity.
The expansion~\eqref{eq:local} converges only up to the lowest pole of $\Kc$, which for the near-Buchdahl star lies at $\Om\sim\sqrt\eps$, far below $1/R$.

\section{The soft scale}
\label{sec:soft}

\subsection{Geometry and the soft scale}

For a constant-density star,
\begin{gather}
 C=\frac89-\eps,\qquad
 h(x)=1-Cx^2,\nonumber\\
 N(x)=\frac12\left[3\sqrt{1-C}-\sqrt{h(x)}\right].
 \label{eq:metric}
\end{gather}
The Buchdahl limit~\cite{Buchdahl1959} is $\eps\to0^+$. The central pressure diverges at the bound, but every configuration with $\eps>0$ is regular. Near the center,
\begin{equation}
 N(x)=\frac29\left(x^2+a^2\eps\right)
 +O(x^4,\eps x^2,\eps^2),
 \qquad
 a^2=\frac{81}{8},
 \label{eq:Ncenter}
\end{equation}
so that $N(0)=\frac94\eps+O(\eps^2)$. The two terms in Eq.~\eqref{eq:Ncenter} become comparable at $x\sim\sqrt\eps$, defining a central core of size
\begin{equation}
 r_c\equiv aR\sqrt\eps .
\end{equation}

The core shrinks in areal radius, but light takes longer and longer to cross it. Radial null propagation satisfies $dt=R\,dx/(N\sqrt h)$, and hence
\begin{align}
 T_{\rm opt}
 &=R\int_0^1\frac{dx}{N\sqrt h}=
 \frac{9R}{2}
 \int_0^\infty\frac{dx}{x^2+a^2\eps}+O(R)\nonumber
 \\
 &
 =
 \frac{\pi R}{\sqrt{2\eps}}+O(R) .
 \label{eq:optical}
\end{align}
The corresponding dynamical scale, measured in asymptotic time, is
\begin{equation}
 \omega_{\rm soft}R\sim\sqrt\eps ,
\end{equation}
which is the scale of the scalar resonances found in Ref.~\cite{Flambaum2012}. The frequency is low only as measured from infinity: the proper frequency at the center, $\omega/N(0)\sim\eps^{-1/2}/R$, diverges. The radius and compactness of the star stay finite throughout. 

\subsection{Double-scaling limit and central solution}

To zoom into the core while keeping the frequency at this scale, we define
\begin{equation}
 y\equiv\frac{x}{\sqrt\eps},
 \qquad
 \lambda\equiv\Om\sqrt{\frac{2}{\eps}} .
 \label{eq:scales}
\end{equation}
We then take $\eps\to0$ at fixed $y$ and $\lambda$. In the core $\sqrt h=1+O(\eps)$, and Eq.~\eqref{eq:Ncenter} gives
\begin{equation}
 \alpha=\frac29\,\eps^2y^2(y^2+a^2)\left[1+O(\eps)\right],
 \qquad
 \beta=\frac92\,\frac{y^2}{y^2+a^2}\left[1+O(\eps)\right].
\end{equation}
At leading order, the monopole equation reduces to an inner equation independent of $\eps$,
\begin{equation}
 \frac{d}{dy}\!\left[
 y^2(y^2+a^2)\frac{d\phi_{\rm in}}{dy}
 \right]
 +
 \frac{a^2\lambda^2y^2}{y^2+a^2}\phi_{\rm in}=0 .
 \label{eq:inner}
\end{equation}
The equation can be solved exactly. With
\begin{equation}
 y=a\tan\theta ,
 \qquad
 v=\tan\theta\,\phi_{\rm in},
\end{equation}
the inner equation~\eqref{eq:inner} becomes
\begin{equation}
 \frac{d^2v}{d\theta^2}
 +
 \left[
 \lambda^2-2\sec^2\theta
 \right]v=0 ,
 \label{eq:PT}
\end{equation}
a trigonometric P\"oschl--Teller problem on $0\le\theta<\pi/2$. The solution regular at the center and normalized by $\phi_{\rm in}(0)=1$ is
\begin{equation}
 \phi_{\rm in}(y)
 =
 \frac{
 \cos(\lambda\theta)
 -\lambda\cot\theta\,\sin(\lambda\theta)
 }{1-\lambda^2},
 \qquad
 \theta=\arctan\frac{y}{a}.
 \label{eq:innersol}
\end{equation}
The apparent singularity at $\lambda=\pm1$ is removable.

For matching to the outer region we need the large-$y$ expansion,
\begin{equation}
 \phi_{\rm in}
 =
 C_0(\lambda)
 \left[
 1+\frac{a^2\lambda^2}{2y^2}
 \right]
 +\frac{C_3(\lambda)}{y^3}
 +O(y^{-4}),
 \label{eq:innerexp}
\end{equation}
where
\begin{equation}
 C_0(\lambda)
 =
 \frac{\cos(\pi\lambda/2)}{1-\lambda^2},
 \qquad
 C_3(\lambda)
 =
 -\frac{a^3\lambda}{3}
 \sin\frac{\pi\lambda}{2}.
 \label{eq:C0C3}
\end{equation}
At large $y$ the two independent solutions behave as $1$ and $y^{-3}$. The $y^{-2}$ term follows from the constant one, while $C_3$ measures how much of the $y^{-3}$ solution the core produces.

To leading order in $\eps$, the interior Dirichlet modes are the zeros of $C_0$. The nontrivial zeros occur at
\begin{equation}
 \lambda_n=2n+3,
 \qquad
 n=0,1,\ldots,
 \label{eq:softtower}
\end{equation}
or, in terms of the dimensionless frequency,
\begin{equation}
 \Om_n
 =
 \lambda_n\sqrt{\frac{\eps}{2}} ,
 \qquad
 \Om_{n+1}-\Om_n=\sqrt{2\eps}.
\end{equation}
As $\eps\to0$, every mode moves toward zero frequency, and the spacing between neighboring modes shrinks as $\sqrt\eps$.

\section{The critical response}
\label{sec:response}

\subsection{Matching the core to the surface}

The inner and outer regions overlap for $\sqrt\eps\ll x\ll1$. Dividing Eq.~\eqref{eq:innerexp} by $C_0$ and using $y=x/\sqrt\eps$ gives
\begin{equation}
 \frac{\phi_{\rm in}}{C_0}
 =
 1+\frac{a^2\lambda^2}{2}\frac{\eps}{x^2}
 +\Fc(\lambda)\frac{\eps^{3/2}}{x^3}
 +\cdots ,
 \label{eq:inneroverlap}
\end{equation}
where $\Fc(\lambda)\equiv C_3/C_0$ is
\begin{equation}
 \Fc(\lambda)
 =
 -\frac{a^3}{3}\lambda(1-\lambda^2)
 \tan\frac{\pi\lambda}{2}.
 \label{eq:F}
\end{equation}
The $x^{-2}$ term is the frequency correction to the regular solution. The $x^{-3}$ term is the second static solution, which the core produces.

Let $\alpha_0$ and $\beta_0$ denote the coefficients of Eq.~\eqref{eq:radial} at $\eps=0$. Since the overlap expansion contains no $\eps^{1/2}$ term, the outer solution, normalized to match Eq.~\eqref{eq:inneroverlap}, takes the form
\begin{equation}
 \phi_{\rm out}
 =
 1+\eps\,\phi_1(x)
 +\eps^{3/2}\phi_{3/2}(x)
 +\cdots .
 \label{eq:outerexp}
\end{equation}
At order $\eps$,
\begin{equation}
 (\alpha_0\phi_1')'
 =
 -\frac{\lambda^2}{2}\beta_0 .
 \label{eq:phi1eq}
\end{equation}
Matching to Eq.~\eqref{eq:inneroverlap} removes the homogeneous $x^{-3}$ branch at this order, leaving
\begin{equation}
 \alpha_0\phi_1'
 =
 -\frac{\lambda^2}{2}B_0(x),
 \qquad
 B_0(x)\equiv\int_0^x\beta_0(z)\,dz .
\end{equation}
At the surface,
\begin{equation}
 \phi_1'(1)
 =
 -\frac92\,I_\beta\,\lambda^2,
 \qquad
 I_\beta\equiv B_0(1).
 \label{eq:phi1surface}
\end{equation}

At order $\eps^{3/2}$ the outer equation is homogeneous,
\begin{equation}
 (\alpha_0\phi_{3/2}')'=0 .
\end{equation}
Matching to the $x^{-3}$ term in Eq.~\eqref{eq:inneroverlap} fixes its conserved flux. Since $\alpha_0\simeq\frac29x^4$ near the center,
\begin{equation}
 \alpha_0\phi_{3/2}'
 =
 -\frac23\,\Fc(\lambda).
\end{equation}
Using $\alpha_0(1)=1/9$ gives
\begin{equation}
 \phi_{3/2}'(1)
 =
 -6\Fc(\lambda).
 \label{eq:phi32surface}
\end{equation}
Since $\alpha_0\phi_{3/2}'$ is constant, the flux sourced in the core is the same at the surface.

Using Eq.~\eqref{eq:Kdef}, the surface response is
\begin{equation}
 \Kc(\Om,\eps)
 =
 -\frac92 I_\beta\lambda^2\eps
 -6\Fc(\lambda)\eps^{3/2}
 +o(\eps^{3/2}) .
 \label{eq:main}
\end{equation}
The correction from $\phi(1)$ in the denominator is $O(\eps^2)$. The outer coefficients, the closed form of $I_\beta$, and the consistency of the overlap are given in App.~\ref{app:matching}.

In Eq.~\eqref{eq:main}, the first term, $-9I_\beta\Om^2$, is the ordinary quadratic response of the star. The second comes from the core and reaches the surface through the second static solution. Equation~\eqref{eq:main} holds at fixed $\lambda$ away from the poles. Subleading corrections move the poles from $\lambda_n$ to the exact Dirichlet eigenvalues $\lambda_n^{\rm D}=\lambda_n+O(\eps)$ (App.~\ref{app:matching}), and these corrections must be kept to work near a pole.

\subsection{Critical response and spectral representation}

The core term in Eq.~\eqref{eq:main} also contributes at quadratic order. Expanding Eq.~\eqref{eq:F} at small $\lambda$,
\begin{equation}
 -6\Fc(\lambda)
 =
 \pi a^3\lambda^2+O(\lambda^4),
\end{equation}
and using $\lambda^2=2\Om^2/\eps$, the core corrects the quadratic coefficient,
\begin{equation}
 k_2(\eps)
 =
 -9I_\beta+2\pi a^3\sqrt\eps+O(\eps).
 \label{eq:k2}
\end{equation}
The $\sqrt\eps$ term is nonanalytic in $\eps$, but $k_2$ stays finite. We confirm this term independently from the Riccati form of Eq.~\eqref{eq:radial} (App.~\ref{app:riccati}).

Subtracting the full quadratic term leaves the contribution of the core,
\begin{align}
 \Delta\Kc
 &\equiv
 \Kc-k_2(\eps)\Om^2
 =
 \eps^{3/2}G(\lambda)+o(\eps^{3/2}),
 \nonumber\\
 G(\lambda)
 &=
 a^3\left[
 2\lambda(1-\lambda^2)\tan\frac{\pi\lambda}{2}
 -\pi\lambda^2
 \right].
 \label{eq:G}
\end{align}
\begin{figure}
 \includegraphics[width=\columnwidth]{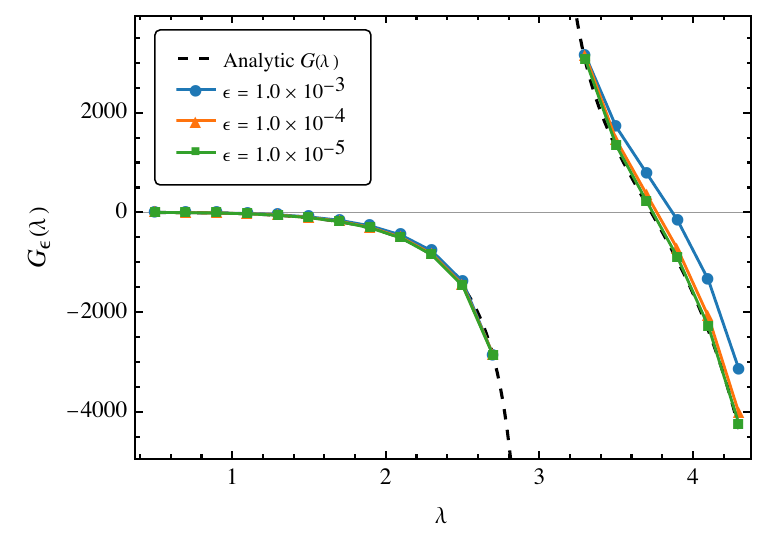}
\caption{Critical response $G_\eps(\lambda)\equiv\eps^{-3/2}\bigl[\Kc-k_2(\eps)\Om^2\bigr]$ obtained by solving the $\ell=0$ radial equation~\eqref{eq:radial} numerically on the exact constant-density background~\eqref{eq:metric}, for $\eps=10^{-3},10^{-4},10^{-5}$ (markers). The exact $k_2(\eps)$ is subtracted at each $\eps$. The dashed curve is the analytic $G(\lambda)$ of Eq.~\eqref{eq:G}. The pole at $\lambda_0=3$ is the lowest soft mode. The numerical curves converge to $G(\lambda)$, with deviations decreasing as $\sqrt\eps$.}
 \label{fig:collapse}
\end{figure}

Figure~\ref{fig:collapse} compares $G(\lambda)$ with direct numerical integration. By construction, $G(\lambda)=O(\lambda^4)$ near the origin. When $\Om\sim\sqrt\eps$, all higher-derivative terms are of the same size, and $G$ sums them.

To see the poles, we use
\begin{equation}
 \tan\frac{\pi\lambda}{2}
 =
 \frac{4\lambda}{\pi}
 \sum_{m=0}^\infty
 \frac{1}{(2m+1)^2-\lambda^2}.
\end{equation}
The apparent pole at $\lambda=1$ cancels against the factor $1-\lambda^2$. Relabeling the remaining poles by $\lambda_n=2n+3$ and changing the summation index gives
\begin{equation}
 G(\lambda)
 =
 -\frac{8a^3}{\pi}\lambda^4
 \sum_{n=0}^\infty
 \frac{\lambda_n^2-1}
 {\lambda_n^2(\lambda_n^2-\lambda^2)} .
 \label{eq:spectral}
\end{equation}
This writes $G$ as a sum over the interior modes. Near a pole,
\begin{equation}
 G(\lambda)
 \simeq
 \frac{A_n}{\lambda-\lambda_n},
 \qquad
 A_n
 =
 \frac{4a^3}{\pi}
 \lambda_n(\lambda_n^2-1).
 \label{eq:residue}
\end{equation}
To leading order, the residue of $\Kc$ in $\lambda$ is $A_n\eps^{3/2}$, which scales like the core volume, $r_c^3/R^3=a^3\eps^{3/2}$. The residues are positive, as they must be because $\Kc$ decreases monotonically in $\Om^2$ (App.~\ref{app:foster}).

Expanding Eq.~\eqref{eq:spectral} about $\lambda=0$ gives the higher coefficients. For $j\ge2$,
\begin{equation}
 k_{2j}
 =
 -\frac{2^{j+3}a^3}{\pi}
 \eps^{3/2-j}
 \sum_{n=0}^\infty
 \frac{\lambda_n^2-1}{\lambda_n^{2j}}
 +
 o\!\left(\eps^{3/2-j}\right).
 \label{eq:allcoeffs}
\end{equation}
In particular,
\begin{equation}
 k_4
 =
 -\frac{243\pi(12-\pi^2)}
 {16\sqrt2}\,
 \eps^{-1/2}
 +O(1).
 \label{eq:k4}
\end{equation}
The Riccati equation gives the same coefficient directly, and shows that the divergence comes from the core, $x\sim\sqrt\eps$ (App.~\ref{app:riccati}). So $k_2$ stays finite, while every coefficient from $k_4$ on diverges,
\begin{equation}
 k_{2j}\propto\eps^{3/2-j},
 \qquad j\ge2 .
\end{equation}

The pole sum also gives the radius of convergence. Expanding each pole in powers of $\lambda^2$ requires $|\lambda|<\lambda_0=3$, so to leading order
\begin{equation}
 |\Om|
 <
 3\sqrt{\frac{\eps}{2}} .
 \label{eq:radius}
\end{equation}
The expansion fails at the frequency of the lowest mode. Away from the poles, the response itself stays small: the coefficients are large only because the poles of $G(\lambda)$ sit close to the origin in $\Om$.

\section{From response to observables}
\label{sec:observables}

\subsection{Exterior propagation and scattering}

The cavity response is the boundary condition for waves in the Schwarzschild exterior. Defining
$u(r)\equiv r\phi(r)$, 
the exterior monopole equation takes the Schr\"odinger form
\begin{equation}
 \frac{d^2u}{dr_*^2}
 +
 \left[
 \omega^2-V_0(r)
 \right]u=0,
 \qquad
 V_0(r)=f(r)\frac{2M}{r^3},
 \label{eq:exteriorwave}
\end{equation}
where $dr_*/dr=f^{-1}$. At the stellar surface, Eq.~\eqref{eq:Kdef} fixes the logarithmic derivative of $u$,
\begin{equation}
 q(\omega)
 \equiv
 \left.\frac{u_{,*}}{u}\right|_{r=R}
 =
 \frac{f_R}{R}\left[1+\Kc(\Om)\right],
 \label{eq:qK}
\end{equation}
where a star denotes differentiation with respect to $r_*$.

Let $u_\pm$ denote the exterior Jost solutions, normalized at infinity as
\begin{equation}
 u_\pm(r)\sim e^{\pm i\omega r_*}.
\end{equation}
It is useful to define
\begin{equation}
 D_\pm(\Kc)
 \equiv
 u_{\pm,*}(R)
 -
 \frac{f_R}{R}
 \left[1+\Kc(\Om)\right]u_\pm(R).
 \label{eq:Dpm}
\end{equation}
Writing the exterior solution as $u=A_{\rm in}u_-+A_{\rm out}u_+$ and defining $S_0\equiv-A_{\rm out}/A_{\rm in}$, the boundary condition $u_{,*}=qu$ at $r=R$ gives the monopole $S$ matrix
\begin{equation}
 S_0(\Kc)
 =
 \frac{D_-(\Kc)}{D_+(\Kc)} .
 \label{eq:Smatrix}
\end{equation}
For real $\omega$ and real $\Kc$, $u_-=u_+^*$ and hence $D_-=D_+^*$, so $|S_0|=1$: from outside, nothing is absorbed. We define the scattering amplitude by
\begin{equation}
 f_0(\Kc)
 =
 \frac{S_0(\Kc)-1}{2i\omega}.
 \label{eq:f0}
\end{equation}

How much does the amplitude change when the interior response changes? For two responses $\Kc_a$ and $\Kc_b$, subtracting the corresponding $S$ matrices and using
\begin{equation}
 W[u_-,u_+]
 \equiv
 u_-u_{+,*}-u_{-,*}u_+
 =
 2i\omega
 \label{eq:jostwronskian}
\end{equation}
gives
\begin{equation}
 f_0[\Kc_a]-f_0[\Kc_b]
 =
 -\frac{f_R}{R}
 \frac{\Kc_a-\Kc_b}
 {D_+(\Kc_a)D_+(\Kc_b)} .
 \label{eq:scatteringdifference}
\end{equation}
The interior enters only through $\Kc_a-\Kc_b$; the two factors of $D_+$ come from the exterior. Away from zeros of $D_+$ these factors are finite, so a change $\Delta\Kc=O(\eps^{3/2})$ changes $f_0$ at the same order. Near a zero of $D_+$ the denominator is small, and the change can be much larger. The zeros satisfy $D_+(\Kc)=0$, or equivalently
\begin{equation}
 \Kc=\Kc_{\rm out}
 \equiv
 \frac{R}{f_R}
 \left.\frac{u_{+,*}}{u_+}\right|_{r=R}-1 .
 \label{eq:Kout}
\end{equation}

\subsection{Off-resonant suppression}

We first consider frequencies away from zeros of $D_+$, and compare the full response with its quadratic term,
\begin{equation}
 \Kc_{\rm quad}(\Om,\eps)
 =
 k_2(\eps)\Om^2 .
\end{equation}
From Sec.~\ref{sec:response}, the difference is
\begin{equation}
 \Kc-\Kc_{\rm quad}
 =
 \eps^{3/2}G(\lambda)
 +o(\eps^{3/2})
\end{equation}
at fixed $\lambda$ away from the poles. There $\Kc=O(\eps)$, while the exterior denominator at zero frequency is nonzero, so $D_+$ can vanish only very close to a pole of $\Kc$.

When $\Om\sim\sqrt\eps$, both $\Kc$ and $\Kc_{\rm quad}$ go to zero, so we can evaluate the exterior factors in Eq.~\eqref{eq:scatteringdifference} at zero frequency and zero response. The relative corrections are $O(\Om)\sim O(\sqrt\eps)$ and $O(\Kc)\sim O(\eps)$. The zero-frequency solution normalized to approach unity at infinity is (App.~\ref{app:exterior})
\begin{equation}
 u_0(r)
 =
 -\frac{r}{2M}\ln f(r).
 \label{eq:staticjost}
\end{equation}
It satisfies
\begin{equation}
 u_{0,*}(R)-\frac{f_R}{R}u_0(R)
 =
 -\frac{1}{R},
 \label{eq:Dstatic}
\end{equation}
so that
\begin{equation}
 D_+(0)=-\frac{1}{R}.
\end{equation}
Equation~\eqref{eq:scatteringdifference} then gives
\begin{equation}
 \frac{\Delta f_0}{R}
 \equiv
 \frac{
 f_0[\Kc]-f_0[\Kc_{\rm quad}]
 }{R}
 =
 -f_R\,\eps^{3/2}G(\lambda)
 +o(\eps^{3/2}).
 \label{eq:offresgeneral}
\end{equation}
Since $f_R\to1/9$ at the Buchdahl limit,
\begin{equation}
 \frac{\Delta f_0}{R}
 =
 -\frac{\eps^{3/2}}{9}G(\lambda)
 +o(\eps^{3/2}).
 \label{eq:offres}
\end{equation}

At fixed $\lambda$, all the higher-derivative terms must be summed into $G(\lambda)$, but together they change the scattering amplitude only at order $\eps^{3/2}$. The expansion fails, yet off resonance the signal stays small.

The phase shift changes at an order smaller by $\omega R\sim\sqrt\eps$. Writing $S_0=e^{2i\delta_0}$ and expanding the difference at low frequency gives
\begin{equation}
 \Delta\delta_0
 =
 \omega\,\Delta f_0
 +o(\eps^2)
 =
 -\frac{\lambda}{9\sqrt2}\,
 \eps^2G(\lambda)
 +o(\eps^2).
 \label{eq:offresphase}
\end{equation}
\subsection{Resonances near the soft poles}

Resonances of the full scattering problem are zeros of $D_+$, that is, solutions of
\begin{equation}
 \Kc(\Om,\eps)=\Kc_{\rm out}(\Om),
 \label{eq:rescond}
\end{equation}
with $\Kc_{\rm out}$ given in Eq.~\eqref{eq:Kout}. A pole of $\Kc$ satisfies a Dirichlet condition at the surface; a resonance satisfies the outgoing condition~\eqref{eq:rescond}. In terms of the surface impedance variable of Ref.~\cite{McLoughlin:2026cnd}, $H\equiv-u_{,*}/u|_{r=R}=-(f_R/R)[1+\Kc]$, so Eq.~\eqref{eq:rescond} is their condition $H=H_{\rm out}$.

At low frequency, $\Kc_{\rm out}$ follows from the static solution (App.~\ref{app:exterior}). Equation~\eqref{eq:Dstatic} gives ${\rm Re}\,\Kc_{\rm out}(0)=-1/[f_Ru_0(R)]$, and the Wronskian~\eqref{eq:jostwronskian} gives ${\rm Im}\,(u_{+,*}/u_+)=\omega/|u_+|^2$. With $u_0(R)=\frac98\ln9$ at the Buchdahl limit,
\begin{equation}
 \Kc_{\rm out}(\Om)
 =
 -\frac{8}{\ln 9}
 +
 i\Om\,\frac{64}{9\ln^2 9}
 +o(\Om).
 \label{eq:Koutexp}
\end{equation}
Since $\Kc=O(\eps)$ away from its poles, it can reach $\Kc_{\rm out}=O(1)$ only very close to a pole.

Let $\lambda_n^{\rm D}$ denote the exact Dirichlet pole at finite $\eps$. Near this pole,
\begin{equation}
 \Kc(\lambda,\eps)
 \simeq
 \frac{A_n\eps^{3/2}}
 {\lambda-\lambda_n^{\rm D}},
 \label{eq:Knearpole}
\end{equation}
where $A_n$ is given in Eq.~\eqref{eq:residue}. The resonance condition~\eqref{eq:rescond} then gives
\begin{equation}
 \lambda_n^{\rm QNM}-\lambda_n^{\rm D}
 =
 \frac{A_n\eps^{3/2}}{\Kc_{\rm out}(\Om_n)},
 \qquad
 \frac{1}{\Kc_{\rm out}}
 =
 -\frac{\ln9}{8}-\frac{i\Om}{9}+o(\Om),
 \label{eq:reslinear}
\end{equation}
where the regular part of $\Kc$, of order $\eps$, has been neglected relative to $\Kc_{\rm out}=O(1)$. Taking real and imaginary parts, with $\Om_n=\lambda_n\sqrt{\eps/2}$, gives
\begin{align}
 {\rm Re}\,\lambda_n^{\rm QNM}-\lambda_n^{\rm D}
 &=
 -\frac{A_n\ln 9}{8}\eps^{3/2}
 +o(\eps^{3/2}),
 \label{eq:resonanceshift}
 \\
 -{\rm Im}\,\lambda_n^{\rm QNM}
 &=
 \frac{\lambda_nA_n}{9\sqrt2}\eps^2
 +o(\eps^2).
 \label{eq:resonanceimag}
\end{align}
The resonance therefore sits very close to the pole of the response, but not on it. Its real shift scales as $\eps^{3/2}$, and its imaginary part is smaller by another factor of $\sqrt\eps$.

\begin{figure}
 \includegraphics[width=\columnwidth]{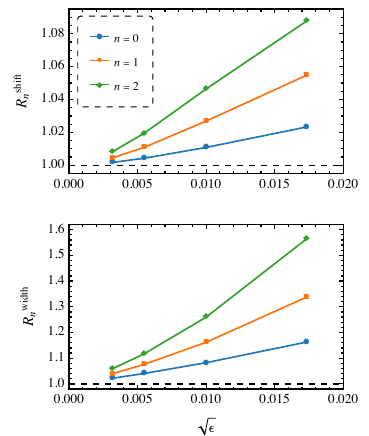}
\caption{Ratios of numerical to analytic resonance parameters,
$R_n^{\rm shift}\equiv({\rm Re}\,\lambda_n^{\rm QNM}-\lambda_n^{\rm D})\big/\bigl(-\tfrac{A_n\ln9}{8}\eps^{3/2}\bigr)$ (top) and
$R_n^{\rm width}\equiv-{\rm Im}\,\lambda_n^{\rm QNM}\big/\bigl(\tfrac{\lambda_nA_n}{9\sqrt2}\eps^{2}\bigr)$ (bottom), for the three lowest soft modes $n=0,1,2$.
Both ratios approach unity as $\eps\to0$, with finite-$\eps$ corrections that grow with $\lambda_n$.}
 \label{fig:resonances}
\end{figure}

With the width defined by
\begin{equation}
 \Gamma_n\equiv-2\,{\rm Im}\,\omega_n^{\rm QNM},
\end{equation}
Eq.~\eqref{eq:resonanceimag} gives
\begin{equation}
 \Gamma_n R
 =
 \frac{A_n\lambda_n}{9}\eps^{5/2}
 =
 \frac{81}{4\sqrt2\pi}
 \lambda_n^2(\lambda_n^2-1)\eps^{5/2}.
 \label{eq:width}
\end{equation}
Figure~\ref{fig:resonances} compares Eqs.~\eqref{eq:resonanceshift} and \eqref{eq:resonanceimag} with the complex roots of Eq.~\eqref{eq:rescond}, found numerically for the three lowest modes.
These resonances are very narrow. Their quality factors grow as $Q_n=\Om_n/(\Gamma_nR)\propto\eps^{-2}$, and their widths are smaller than the spacing between modes by a factor of order $\eps^2$, so neighboring resonances do not overlap.

Ref.~\cite{Flambaum2012} parameterized the widths as \(\Gamma_nR\simeq B\sqrt{\epsilon}\,\Omega_n^4\). Their analytic estimate reproduced the parametric dependence, while fitting the numerical widths in their Fig.~4 gave \(B\simeq28\). Equation~\eqref{eq:width} gives the asymptotic coefficient for each mode, \(B_n^{(0)}=81(1-\lambda_n^{-2})/(\sqrt2\pi)\). For their \(n=4\) mode, corresponding here to \(\lambda_n=9\), \(B_n^{(0)}=80/(\sqrt2\pi)\simeq18.0\); direct numerical roots give effective coefficients $25.1$, $19.5$, and $18.4$ at $\eps=10^{-4}$, $10^{-5}$, and $10^{-6}$, converging to this value as $\eps\to0$.

The same modes therefore barely change the scattering at most frequencies, at order $\eps^{3/2}$, but give an order-one effect inside a narrow window around each resonance.

\subsection{Coarse-grained absorption}
\label{sec:coarse}

The exact scattering problem is lossless, but the resonances become increasingly dense as $\eps\to0$. Consider a frequency resolution $\delta\Om$ satisfying
\begin{equation}
 \sqrt{\eps}\ll\delta\Om\ll\Om\ll1 .
 \label{eq:coarsehierarchy}
\end{equation}
The averaging window then contains many neighboring resonances, while the slowly varying frequency dependence of the response and of the exterior solution can be held fixed across the window. In terms of $\lambda$, the corresponding width $\delta\lambda\equiv\delta\Om\sqrt{2/\eps}$ obeys
\begin{equation}
 1\ll\delta\lambda\ll\lambda .
\end{equation}
This scale separation is not available near the first few poles, such as $\lambda_0=3$, where the isolated-resonance description of Sec.~\ref{sec:observables} applies instead. The smooth coarse-grained limit applies at large $\lambda$, as reached by taking $\eps\to0$ at fixed $\Om$.

The rapidly varying part of the critical response is its pole structure. With the retarded prescription, Lorentzian coarse graining of half-width $\delta\lambda$ replaces each pole factor
\begin{equation}
 \frac{1}{\lambda-\lambda_n+i0}
 \;\longrightarrow\;
 \frac{1}{\lambda-\lambda_n+i\,\delta\lambda}.
\end{equation}
Equivalently, the pole sum in Eq.~\eqref{eq:spectral} is evaluated at $\lambda+i\,\delta\lambda$. Since $\delta\lambda\ll\lambda$, the smooth polynomial factors may be evaluated at the central real frequency, while the rapidly varying tangent in Eq.~\eqref{eq:G} obeys
\begin{equation}
 \tan\frac{\pi(\lambda+i\,\delta\lambda)}{2}
 =
 i+O\!\left(e^{-\pi\,\delta\lambda}\right) .
 \label{eq:tanaverage}
\end{equation}
The coarse-grained response therefore acquires an imaginary part,
\begin{align}
 {\rm Im}\,\overline{\Kc}
 &=
 2a^3\eps^{3/2}\lambda(1-\lambda^2)
 \nonumber\\
 &=
 -\frac{729}{4}\Om^3
 \left(1-\frac{1}{\lambda^2}\right)
 \left[
 1+O\!\left(\frac{\delta\lambda}{\lambda}\right)
 +O\!\left(e^{-\pi\delta\lambda}\right)
 \right],
 \label{eq:ImKcoarse}
\end{align}
where the corrections come from the variation of the smooth envelope across the window and from the exponentially small term in Eq.~\eqref{eq:tanaverage}. Although the microscopic response is real on the real frequency axis away from its poles, an unresolved tower of resonances thus appears as an effective dissipative boundary condition.

Over the same narrow frequency window the exterior Jost functions and the smooth envelope of the response vary slowly and may be held fixed at the central real frequency. Within this frozen-envelope and frozen-exterior approximation, $S_0$ is a fractional linear function of $\Kc$. The analytic continuation then has ${\rm Im}\,\Kc<0$ throughout the upper half plane, while the frozen outgoing response has ${\rm Im}\,\Kc_{\rm out}>0$, so $D_+$ has no zeros there and the Lorentzian average is
\begin{equation}
 \overline{S}_0=S_0(\overline{\Kc}) ,
\end{equation}
as shown in App.~\ref{app:coarse}.

For real $\omega$, $u_-=u_+^*$. With
\begin{equation}
 q=\frac{f_R}{R}\left(1+\overline{\Kc}\right)
\end{equation}
now complex, Eqs.~\eqref{eq:Dpm} and \eqref{eq:jostwronskian} give
\begin{equation}
 |D_+|^2-|D_-|^2
 =
 -4\omega\,{\rm Im}\,q .
\end{equation}
The absorbed fraction is therefore
\begin{equation}
 T\equiv1-|\overline{S}_0|^2
 =
 -\frac{4\omega f_R}{R}\,
 \frac{{\rm Im}\,\overline{\Kc}}{|D_+|^2}.
\end{equation}
Using $D_+=-1/R+O(\Om)$ from Eq.~\eqref{eq:Dstatic} and $f_R\to\frac19$ gives
\begin{equation}
 T
 =
 81\,\Om^4
 \left(1-\frac{1}{\lambda^2}\right)
 \left[
 1+O(\Om)
 +O\!\left(\frac{\delta\lambda}{\lambda}\right)
 +O\!\left(e^{-\pi\delta\lambda}\right)
 \right].
 \label{eq:Tcoarseresult}
\end{equation}

The monopole contribution to the capture cross section is $\overline{\sigma}_a=\pi T/\omega^2$. In the scale-separated coarse-graining limit,
\begin{equation}
 \frac{\sqrt\eps}{\delta\Om}\to0,
 \qquad
 \frac{\delta\Om}{\Om}\to0,
\end{equation}
at fixed $\Om\ll1$, one has $\lambda,\delta\lambda\to\infty$ with $\delta\lambda/\lambda\to0$, and hence
\begin{equation}
 \overline{\sigma}_a
 =
 81\pi\,\omega^2R^4
 \left[1+O(\omega R)\right].
 \label{eq:sigma81pi}
\end{equation}

The matching remains parametrically consistent at large $\lambda$ provided $\Om\ll1$: the large-$y$ expansion of $\phi_{\rm in}$ requires $x\gg a\sqrt\eps\,\lambda=a\sqrt2\,\Om$, so an overlap with the outer region remains whenever $\Om\ll1$ (App.~\ref{app:coarse}). We checked this regime numerically using exact resonance roots at fixed $\Om$ between $0.005$ and $0.05$, with $\eps$ as small as $10^{-9}$ and $\lambda_n$ as large as $223$. Once $\lambda_n$ is large, the width coefficients are stable under further decreases of $\eps$ at the sub-percent level and are insensitive to the outer integration radius. Extrapolating the fixed-$\Om$ results to $\Om\to0$ reproduces $81/(\sqrt2\pi)$ to a relative accuracy of about $10^{-3}$.

As a consistency check within the same asymptotic regime, the isolated-resonance description gives the same leading result. Inserting the widths~\eqref{eq:width} and the level spacing $D=\sqrt{2\eps}/R$ into the optical-model relation~\cite{Flambaum2012} gives
\begin{equation}
 T=\frac{2\pi\Gamma_n}{D}
 =
 81\Om_n^4
 \left(1-\frac{1}{\lambda_n^2}\right),
\end{equation}
which agrees with Eq.~\eqref{eq:Tcoarseresult} at leading order in $1/\lambda$. The pole-by-pole and coarse-grained descriptions therefore match: individual resonances become arbitrarily narrow, while an unresolved collection of them produces a smooth effective absorption.

This result has the same $\omega^2R^4$ scaling as the optical-model cross section of Ref.~\cite{Flambaum2012}, but a different coefficient. That work used the numerically calibrated width $\Gamma_n\simeq28\sqrt{\eps}\,\omega_n^4R^3$ and obtained $\overline{\sigma}_a\simeq390\,\omega^2R^4$. Equation~\eqref{eq:sigma81pi} instead gives the strict low-frequency coefficient $81\pi\simeq254.5$. The difference comes from the width coefficient. At fixed mode number the asymptotic coefficient is
\begin{equation}
 B_n^{(0)}
 =
 \frac{81}{\sqrt2\pi}
 \left(1-\frac{1}{\lambda_n^2}\right),
\end{equation}
while in the fixed-$\Om$ coarse-grained limit the relevant mode number grows and $B_n^{(0)}\to81/(\sqrt2\pi)\simeq18.2$. The value \(B\simeq28\) of Ref.~\cite{Flambaum2012} was obtained by fitting their numerical resonance widths at finite compactness.

\section{Discussion and outlook}
\label{sec:discussion}

We asked when a few low-frequency coefficients are enough to describe a compact object. In the near-Buchdahl star the answer is controlled by two properties of the lowest pole of the cavity response. Its \emph{location} sets how far the local expansion converges. Here it is set by a time delay: the mode spacing $\Delta\Om=\sqrt{2\eps}$ corresponds to the round-trip time $2T_{\rm opt}$ across the redshifted core, so the expansion fails once the frequency becomes comparable to the inverse round-trip time. Its \emph{residue} sets how strongly the mode appears outside. Near the Buchdahl limit the location goes to zero, so the radius of convergence shrinks as $\sqrt{\eps}$ and $k_{2j}\propto\eps^{3/2-j}$ for $j\ge2$, while the residue in $\lambda$ vanishes as $\eps^{3/2}$.

Both scalings come from the same feature of the geometry, the quadratically vanishing central lapse of Eq.~\eqref{eq:Ncenter}. It makes the core slow: the crossing time $\int dx/N$ is cut off only at $x\sim\sqrt\eps$, giving $T_{\rm opt}\propto\eps^{-1/2}$. It also makes the core weakly coupled: outside the core $\alpha_0\simeq\frac29x^4$, so the second static solution falls as $x^{-3}$, and matching it to a core of size $\sqrt\eps$, Eq.~\eqref{eq:inneroverlap}, fixes its coefficient at order $(\sqrt\eps)^3$, the core volume. The redshift that traps the soft modes also hides them.

For the scattering amplitude, this means that at a generic frequency with $\omega R\sim\sqrt{\eps}$, keeping only the quadratic term in the response is wrong only at $O(\eps^{3/2})$, even though for $\lambda>3$ the local expansion does not converge. The divergent coefficients are carried entirely by the soft poles, Eq.~\eqref{eq:spectral}. Which terms are needed depends on the frequency band and the resolution. At generic frequencies $k_2$ alone suffices up to corrections of $O(\eps^{3/2})$. Near a mode its pole must be kept: the resonance sits close to the pole but not on it, with width $\Gamma_nR=O(\eps^{5/2})$, in agreement with the scaling of Ref.~\cite{Flambaum2012}; Eq.~\eqref{eq:introwidth} gives the asymptotic coefficient for each mode, and the fitted value \(B\simeq28\) found there is close to the effective coefficient at \(\eps\sim10^{-4}\). At coarse resolution the poles combine into the smooth dissipative response discussed below. The finite-radius response of Cavity EFT keeps all three regimes at once.

The residues are also positive for any lossless interior with the same self-adjoint structure (App.~\ref{app:foster}), the scalar analogue of the positivity of the surface impedance in Ref.~\cite{McLoughlin:2026cnd}. Positivity bounds the higher coefficients by the location of the lowest pole, $\Om_1^2|k_4|\le|k_2|$~\cite{McLoughlin:2026cnd}, so the pole location alone would allow $|k_4|\propto\eps^{-1}$. The vanishing residues limit it to $\eps^{-1/2}$. Neutron stars have low-frequency, weakly coupled modes of their own, such as $g$-modes, which can limit the dynamical-tide expansion even when their overlap with the tidal field is small. Tests of the bounds of Ref.~\cite{McLoughlin:2026cnd} indicate that they remain valid in the presence of such modes, while the upper bounds become correspondingly weak (M.~P.~Solon, private communication).

The same spectrum also describes the black-hole-like absorption found in Ref.~\cite{Flambaum2012}, in the opposite order of limits. At fixed $\Om$ the resonances become dense, and averaging over a window $\delta\Om\gg\sqrt\eps$ turns the lossless tower of poles into an effective dissipative response with $\overline{\sigma}_a=81\pi\,\omega^2R^4$ (Sec.~\ref{sec:coarse}). The effective absorption is therefore a consequence of finite frequency resolution rather than microscopic dissipation: the exact problem remains lossless. In the time domain, the hierarchy $\delta\Om\gg\sqrt\eps$ corresponds to resolving times shorter than the round-trip time $2T_{\rm opt}$, suggesting that the absorbed flux is flux whose return is not resolved. What carries information about the interior is the magnitude and frequency dependence of this response. The cross section grows as $\omega^2R^4$, unlike the low-frequency cross section of a black hole, which approaches the horizon area~\cite{Unruh:1976fm,Das:1996we}. In this model, an unresolved spectrum of lossless modes appears dissipative to an exterior observer without mimicking a horizon.

The constant-density star isolates a single mechanism, a quadratically vanishing central lapse, in a setting where the soft scale, the residues, the local expansion, and the exterior resonances can all be computed in closed form. At leading order the inner problem depends only on this local form of the lapse, suggesting that other interiors with the same structure behave similarly. Natural next steps are higher multipoles, where a centrifugal term enters the inner problem and will likely change how the residues scale; the spin-2 response, where gravitational constraints and fluid dynamics enter; and realistic stars with large central redshift. More generally, the frequency at which a local description of a compact object fails need not be the frequency at which its interior has an order-one effect on generic scattering.

\begin{acknowledgments}
I am grateful to Steven B. Giddings for many discussions on the Cavity EFT framework on which this work builds, and for careful comments on the draft. I thank James Kwon for helpful discussions, Mikhail Solon for helpful comments and for sharing results prior to publication, and Gleb Gribakin for clarifying details of Ref.~\cite{Flambaum2012}. I also thank Kevin Grosvenor for helpful comments, for clarifying the relation to Ref.~\cite{Dulinayan2026}, for sharing the updated results before posting, and for coordinating. I thank Paolo Pani for drawing my attention to earlier work
on trapped modes and gravitational-wave echoes in ultracompact
stars. I thank Manvi Mehta and Kaitlyn Hillery for their encouragement and support while I completed this work. I acknowledge the use of ChatGPT for Academic Researchers and Claude for assistance throughout this project. This work was supported in part by the Heising-Simons Foundation under grant \#2024-5307. 
\end{acknowledgments}

\appendix
\section{Matching details}
\label{app:matching}

\subsection{Outer coefficients at the Buchdahl limit}

At $\eps=0$, $C=8/9$, $h_0=1-\frac89x^2$, and $N_0=\frac12\bigl(1-\sqrt{h_0}\bigr)$. Using
\begin{equation}
 1-\sqrt{h_0}
 =
 \frac{\frac89x^2}{1+\sqrt{h_0}},
\end{equation}
one finds
\begin{equation}
 \alpha_0=x^2N_0\sqrt{h_0},
 \qquad
 \beta_0=\frac{x^2}{N_0\sqrt{h_0}}
 =\frac94\left(1+\frac{1}{\sqrt{h_0}}\right).
\end{equation}
Near the center,
\begin{equation}
 \alpha_0\simeq\frac29x^4,
 \qquad
 \beta_0\simeq\frac92,
\end{equation}
while at the surface
\begin{equation}
 \alpha_0(1)=f_R|_{\eps=0}=\frac19.
\end{equation}
Integrating $\beta_0$ gives
\begin{equation}
 B_0(x)
 =
 \frac94\left[
 x+\frac{3}{2\sqrt2}\arcsin\frac{2\sqrt2\,x}{3}
 \right],
\end{equation}
and hence
\begin{equation}
 I_\beta
 =
 \frac94+\frac{27}{8\sqrt2}\arcsin\frac{2\sqrt2}{3}
 \simeq5.1877,
 \qquad
 -9I_\beta\simeq-46.689 .
\end{equation}

\subsection{Consistency of the overlap}

Near the center, $B_0\simeq\frac92x$, and Eq.~\eqref{eq:phi1eq} gives
\begin{equation}
 \phi_1'
 \simeq
 -\frac{\lambda^2}{2}
 \frac{\frac92x}{\frac29x^4}
 =
 -\frac{81}{8}\frac{\lambda^2}{x^3},
 \qquad
 \phi_1
 \simeq
 \frac{a^2\lambda^2}{2x^2},
\end{equation}
which reproduces the $x^{-2}$ term of Eq.~\eqref{eq:inneroverlap} with no free parameter. A homogeneous term $c/\alpha_0$ in $\phi_1'$ would generate an $\eps x^{-3}$ term in the overlap. The inner expansion contains an $x^{-3}$ term only at order $\eps^{3/2}$, so $c=0$.

The denominator in
\begin{equation}
 \Kc=\frac{\phi'(1)}{\phi(1)}
\end{equation}
satisfies
\begin{equation}
 \phi(1)=1+\eps\phi_1(1)+\cdots .
\end{equation}
Since the numerator begins at order $\eps$, the denominator correction changes $\Kc$ only at $O(\eps^2)$ away from the soft poles.

\subsection{Position of the Dirichlet poles}

The inner equation~\eqref{eq:inner} holds up to relative corrections of order $\eps$. These include the expansion of the central lapse,
\begin{equation}
 N(0)
 =
 \frac12\left[3\sqrt{1-C}-1\right]
 =
 \frac94\eps-\frac{81}{16}\eps^2+O(\eps^3),
\end{equation}
which rescales $a^2$ by $1+O(\eps)$. The zeros of the constant-branch coefficient therefore move by $O(\eps)$. For the lowest mode,
\begin{equation}
 \lambda_0^{\rm D}
 =
 3-\frac{459}{16}\eps+\frac{13}{81}A_0\eps^{3/2}+O(\eps^2),
\end{equation}
in agreement with direct numerical root finding. The residues are unchanged at leading order.

\section{Independent derivation of the local coefficients}
\label{app:riccati}

The Taylor coefficients of $\Kc$ follow directly from the Riccati form of Eq.~\eqref{eq:radial}, without the inner solution or the spectral sum. Defining
\begin{equation}
 Z\equiv\frac{\alpha\phi'}{\phi},
\end{equation}
one finds
\begin{equation}
 Z'+\frac{Z^2}{\alpha}+\Om^2\beta=0,
 \qquad
 Z(0)=0,
\end{equation}
and $\Kc=Z(1)/\alpha(1)$. Writing $Z=\Om^2Z_1+\Om^4Z_2+\cdots$ gives $Z_1'=-\beta$ and $Z_2'=-Z_1^2/\alpha$, and hence
\begin{equation}
 k_2=-\frac{B(1)}{\alpha(1)},
 \qquad
 k_4=-\frac{1}{\alpha(1)}\int_0^1\frac{B^2}{\alpha}\,dx,
 \qquad
 B(x)\equiv\int_0^x\beta\,dz .
 \label{eq:riccaticoeffs}
\end{equation}

\subsection{Quadratic coefficient}

At finite $\eps$ the integral $B(1)$ differs from $I_\beta$ only in the core, where $\beta\simeq\frac92y^2/(y^2+a^2)$ replaces $\beta_0\simeq\frac92$. Therefore
\begin{equation}
 B(1)
 =
 I_\beta
 -\frac92\sqrt\eps
 \int_0^\infty
 \frac{a^2\,dy}{y^2+a^2}
 +O(\eps)
 =
 I_\beta
 -\frac{9\pi a}{4}\sqrt\eps
 +O(\eps).
\end{equation}
With $\alpha(1)=f_R=\frac19+\eps$,
\begin{equation}
 k_2
 =
 -9I_\beta
 +\frac{81\pi a}{4}\sqrt\eps
 +O(\eps),
\end{equation}
and since $\frac{81\pi a}{4}=2\pi a^3$, this agrees with Eq.~\eqref{eq:k2}.

\subsection{Quartic coefficient}

In the outer region $B_0\simeq\frac92x$ and $\alpha_0\simeq\frac29x^4$ near the center, so $B_0^2/\alpha_0\simeq\frac{729}{8}x^{-2}$. The integral in Eq.~\eqref{eq:riccaticoeffs} is therefore dominated by the core. There, with $y=a\tan\theta$,
\begin{equation}
 B=\frac92\sqrt\eps\,a\,(\tan\theta-\theta),
 \qquad
 \alpha=\frac29\eps^2a^4\tan^2\theta\sec^2\theta,
\end{equation}
and $dx=\sqrt\eps\,a\sec^2\theta\,d\theta$, so that
\begin{equation}
 \int_0^1\frac{B^2}{\alpha}\,dx
 =
 \frac{729}{8a}\,\eps^{-1/2}
 \int_0^{\pi/2}\left(1-\theta\cot\theta\right)^2d\theta
 +O(1).
\end{equation}
Using
\begin{equation}
 \int_0^{\pi/2}\left(1-\theta\cot\theta\right)^2d\theta
 =
 \frac\pi2-\frac{\pi^3}{24}
\end{equation}
and $\alpha(1)=\frac19$,
\begin{equation}
 k_4
 =
 -\frac{243\pi(12-\pi^2)}{16\sqrt2}\,\eps^{-1/2}
 +O(1),
\end{equation}
in agreement with Eq.~\eqref{eq:k4}. The divergence is controlled by the central scaling region $x\sim\sqrt\eps$. In the outer variables it appears as the non-integrable $x^{-2}$ behavior of $B_0^2/\alpha_0$, which is cut off at $x\sim\sqrt\eps$. 

\section{Monotonicity of the cavity response}
\label{app:foster}

The sign of the pole residues follows directly from the radial equation. Let
\begin{equation}
 \psi(x)\equiv\frac{\partial\phi(x)}{\partial\Om^2}
\end{equation}
at fixed normalization $\phi(0)=1$. Differentiating the monopole equation,
\begin{equation}
 (\alpha\phi')'+\Om^2\beta\phi=0,
\end{equation}
with respect to $\Om^2$ gives
\begin{equation}
 (\alpha\psi')'+\Om^2\beta\psi=-\beta\phi .
\end{equation}
Multiplying this equation by $\phi$, subtracting $\psi$ times the original equation, and integrating from the center to the surface yields
\begin{equation}
 \left[
 \alpha(\phi\psi'-\psi\phi')
 \right]_0^1
 =
 -\int_0^1\beta\,\phi^2\,dx .
\end{equation}
The boundary term at the center vanishes because $\alpha\to0$ while $\phi$ and $\psi$ remain regular. Since
\begin{equation}
 \frac{\partial}{\partial\Om^2}
 \left(\frac{\phi'}{\phi}\right)
 =
 \frac{\phi\psi'-\psi\phi'}{\phi^2},
\end{equation}
and $\alpha(1)=f_R$, the cavity response satisfies
\begin{equation}
 \frac{\partial\Kc}{\partial\Om^2}
 =
 -\frac{1}{f_R\,\phi(1)^2}
 \int_0^1\beta\,\phi^2\,dx
 <0 .
 \label{eq:foster}
\end{equation}
Thus $\Kc$ decreases monotonically with $\Om^2$ between successive poles. Near a pole at $\Om_n^2$,
\begin{equation}
 \Kc\simeq\frac{R_n}{\Om^2-\Om_n^2},
\end{equation}
and Eq.~\eqref{eq:foster} requires $R_n>0$. For the near-Buchdahl star,
\begin{equation}
 \Om^2-\Om_n^2
 \simeq
 \eps\lambda_n(\lambda-\lambda_n),
\end{equation}
so
\begin{equation}
 R_n=\eps^{5/2}\lambda_nA_n .
\end{equation}
The positive residues in Eq.~\eqref{eq:residue} follow from $\beta>0$, real coefficients and regularity at the center, and hold for any lossless interior with the same self-adjoint Sturm--Liouville structure. This is the cavity analogue of Foster's reactance theorem~\cite{Foster1924} and of the monotonicity of the Wigner $R$-matrix~\cite{WignerEisenbud1947,Wigner1951}.

\section{The exterior at low frequency}
\label{app:exterior}

\subsection{Static solution}

At $\omega=0$, the monopole equation in the Schwarzschild exterior is
\begin{equation}
 (r^2f\phi')'=0,
\end{equation}
with general solution
\begin{equation}
 \phi=c_1+c_2\ln f.
\end{equation}
The solution with $u=r\phi\to1$ at infinity is
\begin{equation}
 u_0(r)
 =
 -\frac{r}{2M}\ln f(r),
\end{equation}
since
\begin{equation}
 -r\ln\left(1-\frac{2M}{r}\right)\to2M
\end{equation}
as $r\to\infty$. Using $u_{,*}=fu_{,r}$,
\begin{equation}
 u_{0,*}-\frac{f}{r}u_0
 =
 fr\,\phi_0'
 =
 -\frac{rf'}{2M}
 =
 -\frac1r,
\end{equation}
which gives Eq.~\eqref{eq:Dstatic}. At the surface,
\begin{equation}
 u_0(R)
 =
 -\frac{1}{C}\ln f_R
 \;\xrightarrow{\;\eps\to0\;}\;
 \frac98\ln9 .
\end{equation}

\subsection{Outgoing response}

The zero-frequency limit of the outgoing solution is $u_0$, so the real part of $\Kc_{\rm out}$ at leading order follows directly from the static solution. Using the identity above,
\begin{equation}
 \frac{R}{f_R}
 \frac{u_{0,*}(R)}{u_0(R)}
 -1
 =
 -\frac{1}{f_Ru_0(R)}
 \;\xrightarrow{\;\eps\to0\;}\;
 -\frac{8}{\ln9}.
\end{equation}

The leading imaginary part is fixed by flux conservation. Since $u_+^*=u_-$ for real $\omega$, Eq.~\eqref{eq:jostwronskian} gives
\begin{equation}
 u_+^*u_{+,*}
 -
 u_{+,*}^*u_+
 =
 2i\omega,
\end{equation}
and therefore
\begin{equation}
 {\rm Im}\,\frac{u_{+,*}}{u_+}
 =
 \frac{\omega}{|u_+|^2}.
\end{equation}
As $\omega\to0$, $u_+(R)\to u_0(R)$, so
\begin{equation}
 {\rm Im}\,\Kc_{\rm out}
 =
 \frac{\Om}{f_Ru_0(R)^2}
 +o(\Om)
 \;\xrightarrow{\;\eps\to0\;}\;
 \frac{64}{9\ln^2 9}\,\Om
 +o(\Om).
\end{equation}
Thus
\begin{equation}
 \Kc_{\rm out}(\Om)
 =
 -\frac{8}{\ln9}
 +
 i\,\frac{64}{9\ln^2 9}\Om
 +o(\Om)
\end{equation}
to the orders required for the leading resonance displacement and width. Direct numerical integration of Eq.~\eqref{eq:exteriorwave} at fixed $\eps$ gives
\begin{align}
 {\rm Re}\,\Kc_{\rm out}&=-\frac{1}{f_Ru_0(R)}+O(\Om^2\ln\Om),\nonumber\\
 {\rm Im}\,\Kc_{\rm out}&=\frac{\Om}{f_Ru_0(R)^2}
 \bigl[1+2\pi M\omega+\cdots\bigr].
\end{align}
The relative $O(\Om)$ correction in the imaginary part is the low-frequency expansion of the gravitational Sommerfeld factor associated with the long-range $1/r$ tail. At $\Om_n\sim\sqrt\eps$ it therefore gives relative $O(\sqrt\eps)$ corrections to the widths in Eq.~\eqref{eq:width}.

\section{Coarse graining the cavity response}
\label{app:coarse}

Here we give the technical steps behind Sec.~\ref{sec:coarse}. We use a Lorentzian frequency average of half-width $\delta\lambda$,
\begin{equation}
 \langle f\rangle(\lambda)
 =
 \int_{-\infty}^{\infty}d\lambda'\,
 \frac{1}{\pi}
 \frac{\delta\lambda}
 {(\lambda'-\lambda)^2+\delta\lambda^2}\,
 f(\lambda').
\end{equation}
For a function analytic in the upper half plane and sufficiently well behaved at large $|\lambda'|$, contour integration gives
\begin{equation}
 \langle f\rangle(\lambda)
 =
 f(\lambda+i\,\delta\lambda).
 \label{eq:lorentzaverage}
\end{equation}
In the application below we use this identity only for the rapidly varying pole-dependent part of the response, while holding the smooth envelope fixed across the averaging window.

The hierarchy
\begin{equation}
 1\ll\delta\lambda\ll\lambda
 \label{eq:coarseapphierarchy}
\end{equation}
means that the window contains many poles of the soft spectrum, whose leading spacing is $\Delta\lambda=2$, while the residues and other smooth factors vary little across it. This scale separation is not available near the first few poles, such as $\lambda_0=3$, where the isolated-resonance description should be used instead. The smooth coarse-grained limit applies at large $\lambda$, as reached by taking $\eps\to0$ at fixed $\Om$.

With the $e^{-i\omega t}$ convention, the retarded boundary value is obtained from the upper half frequency plane, so the real poles of the lossless response are understood with the $+i0$ prescription. The rapidly varying part of Eq.~\eqref{eq:G} is therefore averaged according to
\begin{equation}
 \left\langle
 \tan\frac{\pi\lambda}{2}
 \right\rangle
 =
 \tan\frac{\pi(\lambda+i\,\delta\lambda)}{2}
 =
 i+O\!\left(e^{-\pi\delta\lambda}\right).
 \label{eq:tanaverageapp}
\end{equation}
Evaluating the polynomial prefactor at the central real frequency gives
\begin{align}
 {\rm Im}\,\overline{\Kc}
 &=
 2a^3\eps^{3/2}\lambda(1-\lambda^2)
 \nonumber\\
 &=
 -\frac{729}{4}\Om^3
 \left(1-\frac{1}{\lambda^2}\right)
 \left[
 1+O\!\left(\frac{\delta\lambda}{\lambda}\right)
 +O\!\left(e^{-\pi\delta\lambda}\right)
 \right],
 \label{eq:ImKcoarseapp}
\end{align}
where $a^3=729/(16\sqrt2)$ and
$\eps^{3/2}\lambda^3=2\sqrt2\,\Om^3$.
Thus a response that is real between the microscopic poles acquires a smooth negative imaginary part after the poles are unresolved.

Across the same window, $\delta\Om\ll\Om$, so the exterior Jost functions and the smooth envelope of the response may be held fixed at the central real frequency $\lambda_c$. Within this frozen-envelope and frozen-exterior approximation, $S_0$ is a fractional linear function of the rapidly varying part of $\Kc$. For ${\rm Im}\,z>0$,
\begin{equation}
 {\rm Im}\tan\frac{\pi z}{2}>0,
\end{equation}
while
\begin{equation}
 2a^3\lambda_c(1-\lambda_c^2)<0
\end{equation}
for $\lambda_c>1$. Hence ${\rm Im}\,\Kc(z)<0$ throughout the upper half plane. Because the frozen outgoing response has ${\rm Im}\,\Kc_{\rm out}>0$, the condition $\Kc=\Kc_{\rm out}$ cannot be satisfied there. Thus $D_+\neq0$, $S_0$ is analytic in the upper half plane, and Eq.~\eqref{eq:lorentzaverage} gives
\begin{equation}
 \overline{S}_0
 =
 S_0(\overline{\Kc})
\end{equation}
to the order required here.

Writing
\begin{equation}
 q=\frac{f_R}{R}\left(1+\overline{\Kc}\right),
\end{equation}
for real $\omega$, $u_-=u_+^*$, and the definitions~\eqref{eq:Dpm} and the Jost Wronskian~\eqref{eq:jostwronskian} give
\begin{equation}
 |D_+|^2-|D_-|^2
 =
 -4\omega\,{\rm Im}\,q .
\end{equation}
Hence
\begin{align}
 T
 &\equiv
 1-|\overline{S}_0|^2
 \nonumber\\
 &=
 -\frac{4\omega f_R}{R}
 \frac{{\rm Im}\,\overline{\Kc}}
 {|D_+|^2}.
 \label{eq:Tcoarseapp}
\end{align}
At low frequency, $D_+=-1/R+O(\Om)$ from Eq.~\eqref{eq:Dstatic}, and $f_R\to1/9$. Substituting Eq.~\eqref{eq:ImKcoarseapp} therefore gives
\begin{equation}
 T
 =
 81\Om^4
 \left(1-\frac{1}{\lambda^2}\right)
 \left[
 1+O(\Om)
 +O\!\left(\frac{\delta\lambda}{\lambda}\right)
 +O\!\left(e^{-\pi\delta\lambda}\right)
 \right],
\end{equation}
which reproduces Eq.~\eqref{eq:Tcoarseresult}. The monopole cross section,
\begin{equation}
 \overline{\sigma}_a
 =
 \frac{\pi T}{\omega^2},
\end{equation}
then gives Eq.~\eqref{eq:sigma81pi} as $\lambda\to\infty$ at fixed $\Om\ll1$.

The same leading result follows from the isolated resonances. Near a resonance, $S_0$ has a pole at $\lambda_{\rm Q}=\lambda_r-i\gamma/2$ and a zero at its complex conjugate,
\begin{equation}
 S_0\simeq
 e^{2i\delta_b}
 \left[
 1-\frac{i\gamma}
 {\lambda-\lambda_r+i\gamma/2}
 \right],
\end{equation}
where $\delta_b$ is a slowly varying background phase. For
\begin{equation}
 \gamma\ll\Delta\lambda\ll\delta\lambda,
\end{equation}
Lorentzian averaging broadens each denominator from $\gamma/2$ to
\begin{equation}
 \delta\lambda+\frac{\gamma}{2}
 \simeq
 \delta\lambda .
\end{equation}
Summing over the evenly spaced resonances then gives
\begin{equation}
 \sum_n
 \frac{1}
 {\lambda-\lambda_{r,n}+i\,\delta\lambda}
 \simeq
 -\frac{i\pi}{\Delta\lambda},
\end{equation}
and therefore
\begin{equation}
 \overline{S}_0
 \simeq
 e^{2i\delta_b}
 \left(
 1-\frac{\pi\gamma}{\Delta\lambda}
 \right).
\end{equation}
Hence
\begin{equation}
 T
 \simeq
 \frac{2\pi\gamma}{\Delta\lambda}
 =
 \frac{2\pi\Gamma_n}{D},
\end{equation}
since the ratio of width to spacing is the same in any frequency variable. With Eq.~\eqref{eq:width} and
\begin{equation}
 D=\frac{\sqrt{2\eps}}{R},
\end{equation}
this reproduces Eq.~\eqref{eq:Tcoarseresult} at leading order in $1/\lambda$. This route uses the same fixed-$\lambda$ asymptotics, so it is a consistency check rather than an independent derivation.

The large-$\lambda$ continuation of the matched asymptotics requires one additional scale separation. The large-$y$ inner expansion is an expansion in $a\lambda/y$, so it requires
\begin{equation}
    y\gg a\lambda,
    \qquad\text{or}\qquad
    x\gg a\sqrt\eps\,\lambda
    =
    a\sqrt2\,\Om .
\end{equation}
More explicitly, in the regime $\sqrt{\eps}\ll\Om\ll1$ one may choose a matching point $x_m\sim\sqrt{\Om}$. Corrections to the critical inner geometry are then $O(x_m^2)=O(\Om)$, while the large-$y$ expansion is controlled by $(a\sqrt2\,\Om/x_m)^2=O(\Om)$. Thus the fixed-$\lambda$ matched asymptotics remain controlled in the fixed-$\Om$ regime at the relative $O(\Om)$ order relevant here. The outer expansion requires $x\ll1$, so an overlap remains whenever $\Om\ll1$, even as $\lambda\to\infty$. Together with Eq.~\eqref{eq:coarseapphierarchy}, the regime of the coarse-grained result is
\begin{equation}
    \sqrt\eps\ll\delta\Om\ll\Om\ll1 ,
\end{equation}
with relative corrections of order $e^{-\pi\delta\lambda}$ from the finite window, $\delta\Om/\Om$ from the variation of the smooth envelope, $O(\delta\Om)$ from the variation of the exterior solution across it, and $O(\Om)$ from the low-frequency exterior expansion. The numerical fixed-$\Om$ check described in Sec.~\ref{sec:coarse} confirms that the width coefficient approaches the predicted large-$\lambda$ limit in this regime.

\bibliographystyle{apsrev4-2}
\bibliography{buchdahl}

\end{document}